# Separating Detection and Dissemination Agents for V2X Misbehavior Alerts Without a Roadside Unit

Krishna Teja Medam
*Dept. of Electrical & Computer Engineering, and Computer Science*
*University of Detroit Mercy*
Detroit, MI, USA
kmedam@udmercy.edu

***Abstract*—When no roadside unit is in reach, connected vehicles that detect misbehavior have to warn each other directly over V2V, and each receiver must decide whether to relay the warning. An in-vehicle design can give detection and forwarding to one integrated agent or to two separate agents, and the choice determines what the forwarding decision can see. This paper measures how much that matters. Using the VeReMi NextGen benchmark (low-density highway, 15 attacks), we replay the dataset’s own beacon receptions to propagate alerts and compare flooding, two separate agents in which the dissemination agent sees only the detector’s reports, and one integrated agent that also sees the raw evidence behind them. Attackers behave honestly, drop, forge or tamper with alerts. With the rule-based CaTCH detector, flooding carries more false accusations than true ones; with a learned detector the order reverses. Using that learned detector, the separate dissemination agent reaches 67 percent fewer vehicles with mistaken accusations than flooding and retains 89 percent of true-alert reach. The integrated agent improves these figures to 80 and 92 percent on the test split, but its advantage does not hold on the validation split. Both designs bring the reach of forged alerts to within 1 percent of the minimum set by the forger’s own broadcast. About half of the forged alerts that still arrive contradict the receiver’s own observations, which suggests a check at the receiver as the next step.**

## I. INTRODUCTION

IEEE 1609.2 lets a vehicle verify who signed a V2X message [1]. It cannot establish that the content is true, so a vehicle with valid credentials can still broadcast a false position, a false speed or a braking event that never happened. Misbehavior detection addresses this with plausibility and consistency checks on the content [2]. A vehicle that detects misbehavior is then expected to report it to a Misbehavior Authority, which can revoke the sender’s credentials [3], [4].

Reporting assumes that a roadside unit (RSU) or a cellular link is in reach. On rural corridors, during RSU maintenance and in early deployments it often is not. Our earlier three-tier architecture [5] handles this case by letting the in-vehicle agent coordinate with nearby vehicles over V2V, but it describes that fallback in a single sentence and does not test it. The practical question in the fallback is what a vehicle should do with an alert it holds: pass it on, or keep it for its own use. A relay that forwards everything also spreads detector errors and forged accusations.

An in-vehicle system has two roles to fill. The detection role judges whether a sender is misbehaving, and the dissemination role decides whether to forward an alert. One integrated agent can fill both, or two separate agents can fill one each. In the second design the dissemination agent works from what the detection agent reports, so separating the roles limits what the forwarding decision can see. This paper asks *how much the forwarding decision needs to see*. It could act on nothing at all (flooding), on the labels and confidences its detector reports, or on the raw evidence behind those labels as well. The answer matters for system design. If detector reports are enough, the two agents can be built and updated separately with a narrow interface between them; if raw evidence is needed, the roles have to be integrated. We compare these options on one public dataset, VeReMi NextGen [6], with the detector held fixed.

The contributions are:

- A V2V propagation model that replays the dataset’s own beacon receptions, so that an alert reaches exactly the vehicles a real beacon reached, together with attackers that drop, forge and tamper with alerts.
- A comparison of two separate agents, one integrated agent and flooding with the same detector, so that the designs differ only in what the forwarding decision sees. A variant of the integrated agent leaves out information on the alert’s originator.
- Measurements for the no-RSU case. The separate agents remove 67% of the mistaken-alert reach of flooding and retain 89% of true-alert reach. The integrated agent raises this to 80% and 92% on Test, an advantage that Validation does not confirm.
- An estimate of what relay rules leave unsolved: the minimum reach a forger obtains from its own broadcast, and how often a delivered alert agrees with what the receiver has itself observed.

## II. RELATED WORK

### *A. Misbehavior Detection*

Van der Heijden et al. survey the field and separate node-centric from data-centric detection [2]; Boualouache and Engel cover the later machine-learning detectors for 5G-era networks [7]. VeReMi [8] and VeReMi Extension [9] made detectors comparable on shared labelled data, and F2MD provides a simulation framework for the same purpose [10]. CaTCH builds each sensor’s stated inaccuracy into its plausibility checks [11]. VeReMi NextGen, used here, supplies 15 attacks, fixed data splits and a reference CaTCH implementation [6].

Learned detectors improve on fixed checks. For position-falsification attacks, So et al. improve precision by over 20% by feeding plausibility checks to KNN and SVM classifiers, with recall within 5% [12], and Sharma and Jaekel combine two consecutive beacons [13]. More recent work uses transformers for platoons [14] and generative adversarial networks intended to withstand adversarial inputs [15]. On VeReMi NextGen itself, Zhang et al. classify attacks from graphs of sender–receiver exchanges [16]. We use a conventional learned detector in the style of [12] and [13], since the subject here is what happens after detection.

### *B. Cooperative and Multi-Agent Approaches*

Several schemes share the detection task. Federated learning trains a common model without pooling raw data [17], [18], and Sedar et al. transfer knowledge among RSUs while guarding against poisoned sources [19]. Multi-agent intrusion detection divides the work among specialized or distributed agents; Bougueroua et al. survey these designs [20], and MAFSID applies five cooperating agents to vehicular intrusion data [21]. These studies report detection performance. How far a resulting alert travels between vehicles, and what a wrong one costs, is outside their evaluation.

### *C. Acting on an Alert*

Kamel et al. propose a reporting protocol for C-ITS [3], and ETSI TS 103 759 specifies reporting to a central authority [4]. Without infrastructure, LEAVE evicts a node once enough neighbors accuse it [22], and Stinger lets one vehicle exclude another at the cost of limiting its own participation [23]. Data-centric trust weighs the evidence behind a report [24], and Gyawali et al. combine a learned detector with reputation [25]. This literature concentrates on whether a report should be believed.

Relaying has its own literature. Flooding causes redundant rebroadcasts and collisions [26], and Wisitpongphan et al. propose probabilistic and timer-based suppression for vehicular networks [27]. Those schemes aim to deliver a trusted message efficiently. For misbehavior alerts the message may itself be false, so its reach has to be measured separately for true, mistaken and forged alerts. Among the works cited above we found no such measurement for V2V relay without an RSU, and this paper provides one.

## III. METHOD

### *A. Dataset*

We use VeReMi NextGen without modification [6]. Each vehicle’s log lists the Cooperative Awareness Messages it received: sender pseudonym, send and receive time, an attacker label, and noisy position, speed, acceleration and heading. Messages are sent at 1 Hz in the style of CAM [28], compared with 10 Hz for the safety messages of SAE J2945/1 [29]. We use the highway_2 scenario (highway, 2 AM, low density) with all 15 attacks and the dataset’s own splits. Train has 482 vehicles and 37,701 messages over 9,000 s, Validation 152 vehicles and 17,977 messages over 1,800 s, and Test 476 vehicles and 44,259 messages over 7,200 s, counted per attack run.

About 20% of Test vehicles are attackers. A sender is heard by a median of 5 vehicles, and a receiver–sender pair exchanges a median of 11 messages. In the Sybil attack (trafficCongestionSybil) every fake identity has its own pseudonym and nothing links it to the transmitting vehicle, so Sybil is scored per identity and reported apart from the other 14 attacks.

### *B. Detectors and Alerts*

Two detectors are used. The first is CaTCH [11], in the dataset authors’ implementation [30] with the parameters they published for highway_2 [6], which were tuned with Optuna [31]. It applies eight plausibility and consistency checks and flags a message if any one fails. The second is learned. It labels each message from 31 features: the eight CaTCH check scores, 15 kinematic features (for example implied against reported speed, heading rate, and time since the sender’s previous beacon) and eight running summaries of that sender. It outputs a label and a confidence.

A vehicle raises an alert about a sender once it has heard at least three messages from that sender and at least half were flagged, and may raise it again 30 s later. A single flagged message is too weak a trigger, since CaTCH flags about 12% of honest messages (Table II).

### *C. Forwarding Rules*

Each vehicle that holds an alert, whether it raised the alert or received it, either forwards it or holds it for its own use. Table I lists the rules compared, and Fig. 1 shows the inputs of the three main configurations.

TABLE I. FORWARDING RULES COMPARED

| Rule | Agents | Detector | Inputs to the forwarding decision |
| --- | --- | --- | --- |
| A | none | CaTCH | none (forwards all) |
| Flood-L | none | learned | none (forwards all) |
| C | two separate | learned | detector reports, originator, provenance |
| B | one integrated | learned | as C, plus raw evidence on the suspect |
| B−orig. | one integrated | learned | as B, without the originator’s record |

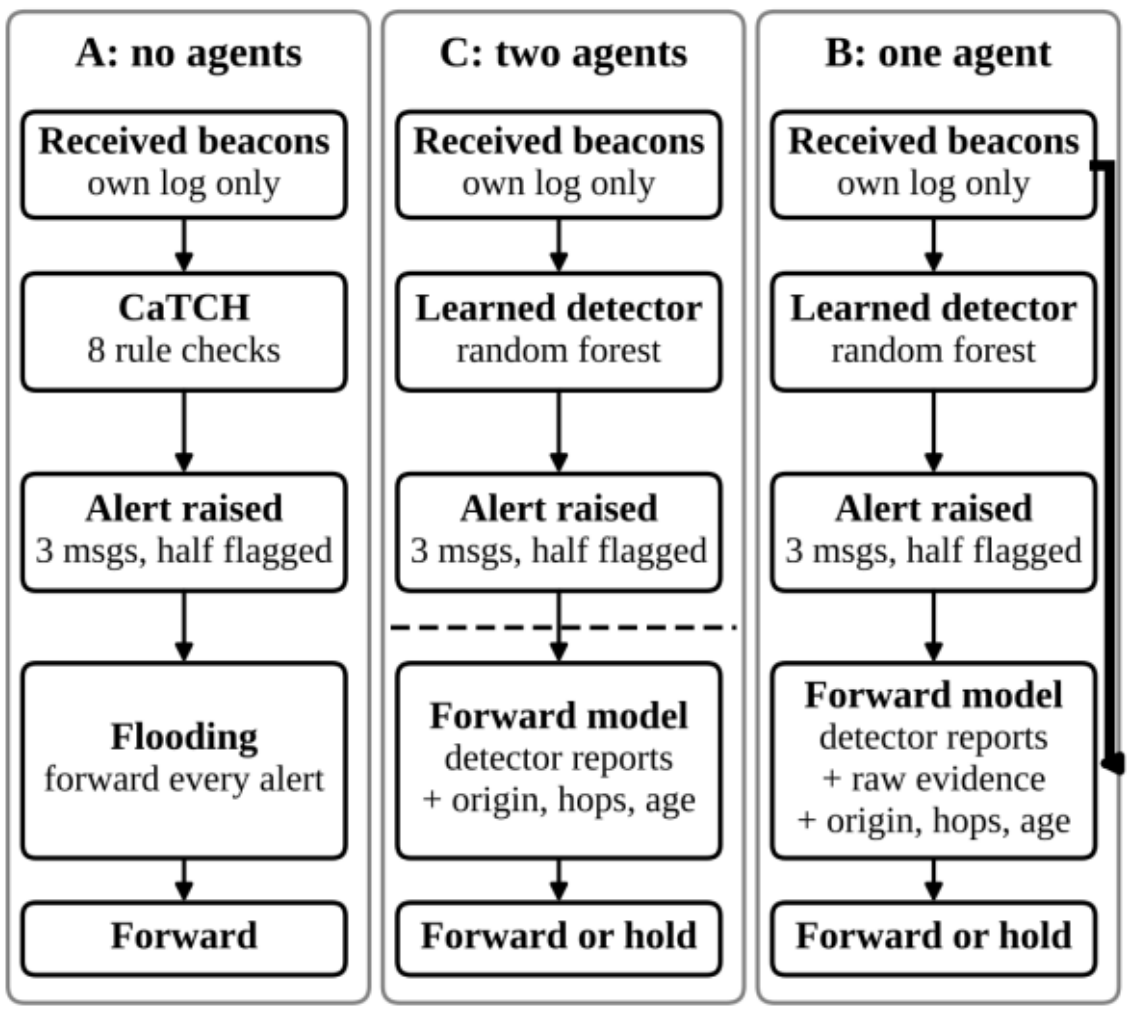

Fig. 1. The three main configurations and the inputs to their forwarding decisions. In C the dashed line separates the two agents. A uses a different detector; C and B share one. The bold line is the raw evidence that only B reads.

*Configuration A* forwards every alert once, using CaTCH. *Flood-L* does the same with the learned detector and is the reference for the learned rules.

*Configuration C* uses two separate agents, and its dissemination agent decides from detector reports. For each received message the detection agent passes on five fields: receiver, sender pseudonym, receive time, label and confidence. From these the forwarding model builds a record of the suspect (messages heard, share flagged, mean, maximum and last confidence), the same record for the vehicle that raised the alert, and the alert’s provenance (hops, age, whether self-raised), giving 14 inputs. It has no access to check scores or kinematics.

*Configuration B* is one integrated agent that fills both roles. Its forwarding decision sees everything C sees and, in addition, the raw evidence about the suspect: failure rates for each check and the kinematic residuals. A variant, B−orig., omits the record of the originating vehicle, to test whether forged alerts are filtered only because the forger has already been caught misbehaving.

The learned rules share the detector, its threshold, the training data and the training target, which is whether the suspect is an attacker. They never see attacker labels, the forged flag or vehicle identifiers as inputs. B and C therefore differ only in what the forwarding decision can see. Given the same inputs, an integrated agent and a separate one would make the same decisions, so we attribute differences between them to the information available and draw no conclusion from the number of agents.

### *D. V2V Propagation Model*

The dataset records one-hop receptions, so relaying has to be modelled. Vehicle $u$ can hand an alert to $v$ only by attaching it to a beacon that the log shows $v$ received from $u$. Each hop costs the wait for $u$'s next beacon plus the recorded reception delay, and a vehicle forwards a given alert at most once. Alerts about one suspect within 30 s of the first form an episode. We checked the event-driven simulator against a second implementation that iterates each episode to a fixed point; for flooding without alert-layer attacks, the two agreed on all 4,288 episodes.

The model assumes that alerts add no channel load. Messages are signed as in IEEE 1609.2 [1], so altering an alert in transit without re-signing it is detected. There is no revocation, since no authority is reachable, and alerts are tied to a pseudonym, so a pseudonym change restarts tracking.

### *E. Attacks on the Alerts*

The attacker vehicles in each run also act on alerts, in one of four ways:

- *Honest*: they behave like any other vehicle at the alert layer.
- *Drop*: they neither raise nor relay alerts.
- *Forge*: they accuse each honest neighbor they hear, once per neighbor every 30 s, with valid credentials. A forger always transmits its own alert.
- *Tamper*: they replace the suspect in a relayed alert with an honest vehicle and re-sign it under their own pseudonym.

In the last three cases attackers raise no genuine alerts. None of the four applies to Sybil, because fake identities cannot be linked to a vehicle.

### *F. Metrics*

*Detection* is scored per message with F1 and false-positive rate, as in the dataset paper. We also report the share of attackers about whom any alert is raised, and the time from the start of an attack to the first alert.

*Dissemination* is scored per episode and by alert class. An alert is *true* if the suspect is an attacker, *mistaken* if an honest suspect was accused through detector error alone, and *forged* if an honest suspect was accused by at least one forger. *Reach* is the number of vehicles that learn of an alert from another vehicle, summed over episodes. *Coverage* is defined over the honest vehicles that are within hearing of the suspect during the episode and have not raised the alert themselves; it is the share of those vehicles that receive the alert. *Latency* is the time from the original alert to a covered vehicle's first copy. *Redundancy* is the number of duplicate copies per vehicle reached.

*Local agreement* describes what the receiver itself has observed when an alert arrives. Applying the alerting rule to its own detector labels, the alert is corroborated (at least three messages heard from the suspect, at least half flagged), contradicted (at least three heard, fewer than half flagged) or unverifiable (fewer than three heard). It is recorded for analysis and does not affect forwarding.

### *G. Training and Selection*

Models are fitted on Train, selected on Validation and reported on Test. For each decision we compare logistic regression, a random forest [32], gradient-boosted trees [33] and a small multilayer perceptron (MLP) [34], implemented in scikit-learn [35], by Validation average precision (AP). Detector confidences on Train are out-of-fold, so that forwarding is not trained on scores the detector gave its own training data. Forwarding models are trained on decisions replayed under all four attacker behaviors.

The forwarding threshold is chosen from {0.1, ..., 0.9, 0.95, 0.98, 0.99}. Among thresholds that keep true-alert coverage on Validation at 95% or more of flooding's, we take the one with the lowest false reach (mistaken plus forged). The detector threshold maximizes vehicle-level F1. The selected detector is a random forest (AP 0.903) with threshold 0.5. The selected forwarding models are MLPs, with threshold 0.95 for C (AP 0.967) and 0.98 for B (AP 0.969). For B, 0.99 also met the coverage condition but had marginally higher false reach (4,545 against 4,538). The variant without originator information uses gradient-boosted trees with threshold 0.99.

Differences between B and C are paired over the 14 non-Sybil attacks and reported with 95% percentile bootstrap intervals from 10,000 resamples of the attacks [36].

## IV. Results

### *A. Detection*

Our run of CaTCH reproduces the published F1 to within 0.0005 on all 15 attacks. Table II compares it with the learned detector. Mean non-Sybil F1 rises from 0.41 to 0.75, and the false-positive rate on honest messages falls from about 12% to 2.7%. The largest gains are on the two acceleration attacks, for which CaTCH has no check. The learned detector is worse on timeDelayAttack (0.043 against 0.126) and remains weak on positionMirroring.

TABLE II. Message-Level Detection on Test

| Attack | A F1 | L F1 | L F1, held out | A FPR | L FPR |
| --- | --- | --- | --- | --- | --- |
| randomPositionOffset | 0.790 | 0.944 | 0.942 | 0.113 | 0.025 |
| zeroSpeedReport | 0.770 | 0.951 | 0.933 | 0.113 | 0.024 |
| randomSpeedOffset | 0.665 | 0.926 | 0.869 | 0.111 | 0.027 |
| constantPositionOffset | 0.646 | 0.804 | 0.727 | 0.116 | 0.025 |
| constantSpeedOffset | 0.545 | 0.917 | 0.885 | 0.116 | 0.025 |
| reversedHeading | 0.509 | 0.604 | 0.384 | 0.112 | 0.027 |
| dosAttack | 0.502 | 0.973 | 0.655 | 0.119 | 0.026 |
| suddenConstantSpeed | 0.295 | 0.642 | 0.581 | 0.135 | 0.034 |
| dataReplay | 0.279 | 0.803 | 0.341 | 0.126 | 0.033 |
| positionMirroring | 0.186 | 0.348 | 0.172 | 0.124 | 0.027 |
| suddenStop | 0.177 | 0.862 | 0.307 | 0.119 | 0.030 |
| timeDelayAttack | 0.126 | 0.043 | 0.038 | 0.121 | 0.026 |
| accelerationMultiplication | 0.116 | 0.852 | 0.731 | 0.116 | 0.029 |
| feignedBraking | 0.067 | 0.840 | 0.726 | 0.120 | 0.026 |
| **Mean, 14 non-Sybil** | **0.405** | **0.751** | **0.592** | **0.119** | **0.027** |
| trafficCongestionSybil | 0.366 | 0.973 | 0.410 | 0.117 | 0.026 |

A is CaTCH and L the learned detector. The held-out column uses gradient-boosted trees; the other L columns use the selected random forest.

The learned detector was trained on examples of these attacks and CaTCH was not, so part of the gain comes from supervision. The held-out column of Table II estimates how much: each attack is scored by a detector trained without it. Mean F1 is then 0.59. The same model type scores 0.74 when the attack is included in training. Held out, it still beats CaTCH on 11 of 14 attacks and loses on positionMirroring, reversedHeading and timeDelayAttack.

At vehicle level, 82% of attackers draw at least one alert with the learned detector and 68% with CaTCH, while the share of honest senders accused at least once falls from 43% to 7.5%. For attackers that are detected, the median time to the first alert, averaged over attacks, is 2.6 s with the learned detector and 4.2 s with CaTCH.

### B. *Effect of the Detector on Flooding*

Table III gives the dissemination results. Sybil is excluded because each fake identity sends about one message, too few to raise an alert.

TABLE III. DISSEMINATION ON TEST, 14 ATTACKS

| Rule | True reach | Mistaken reach | True cov. | Lat. (s) | Red. | Forged reach | Bcasts |
| --- | --- | --- | --- | --- | --- | --- | --- |
| A | 2,298 | 5,242 | 0.79 | 0.50 | 1.97 | 10,865 | 26,736 |
| Flood-L | 2,858 | 901 | 0.83 | 0.49 | 1.89 | 11,046 | 23,330 |
| C | 2,541 | 297 | 0.78 | 0.47 | 1.37 | 9,353 | 11,125 |
| B | 2,629 | 183 | 0.80 | 0.44 | 1.37 | 9,312 | 11,039 |
| B−orig. | 2,667 | 392 | 0.81 | 0.45 | 1.36 | 9,383 | 11,400 |

Reach and coverage are pooled over attacks. Latency (true alerts, per-attack medians) and redundancy are means over attacks. The last two columns are for forging attackers and the others for attackers that are honest at the alert layer.

When every alert is forwarded, the detector determines what spreads. With CaTCH, mistaken alerts reach more vehicles than true ones on each of the 14 attacks, 5,242 against 2,298 in total. With the learned detector the totals are 901 and 2,858, and mistaken alerts lead only on suddenConstantSpeed and timeDelayAttack.

Coverage is high even with CaTCH (0.60 to 0.92 by attack) because most deliveries take one hop; at 2 AM about three vehicles are in range at a time. For the same reason, attackers that drop alerts have little effect, lowering coverage by at most 0.14. Forging does far more damage. Under Configuration A, forged alerts reach about 3 to 12 times as many vehicles as true alerts in the same runs.

### C. *Effect of the Forwarding Inputs*

*Two separate agents.* Compared with Flood-L, Configuration C lowers the reach of mistaken alerts by 67% (297 against 901) and retains 89% of true reach (2,541 against 2,858). Under forging attackers it also sends about half as many broadcasts.

*One integrated agent.* Configuration B lowers mistaken reach by 80% (183) and retains 92% of true reach (2,629). Latency stays within one beacon cycle for every rule. Table IV pairs B and C by attack: B has about 3 points more coverage and lower mistaken and forged reach, with intervals that exclude zero, while latency and redundancy show no clear difference.

TABLE IV. B MINUS C AT THE SELECTED THRESHOLDS, PAIRED OVER 14 ATTACKS

| Metric (per attack) | Mean B − C | 95% interval | Attacks favoring B / tied / C |
| --- | --- | --- | --- |
| True coverage (points) | +2.7 | 0.9 to 5.0 | 11 / 1 / 2 |
| True coverage, forging (points) | +2.7 | 0.8 to 5.2 | 10 / 2 / 2 |
| Mistaken reach | −8.1 | −9.9 to −6.1 | 13 / 1 / 0 |
| Forged reach, forging | −2.9 | −3.7 to −2.1 | 13 / 1 / 0 |
| Forged reach, tampering | 0.0 | −4.1 to 5.1 | 7 / 1 / 6 |
| Median latency (s)† | −0.003 | −0.024 to 0.022 | 7 / 3 / 3 |
| Redundancy | −0.005 | −0.041 to 0.022 | 6 / 1 / 7 |

† 13 attacks: under C, no vehicle was covered for timeDelayAttack.

These comparisons use the selected thresholds, at which B and C operate at different coverage. Fig. 2 therefore shows both models over the whole threshold grid, as an analysis made after selection. At B’s coverage of 79.7%, C would have a false reach of about 13,300 against 12,162 for B. Most of the difference is in mistaken alerts (about 1,510 against 599), and forged reach is similar (about 11,800 against 11,563). Above about 81.4% coverage the advantage disappears.

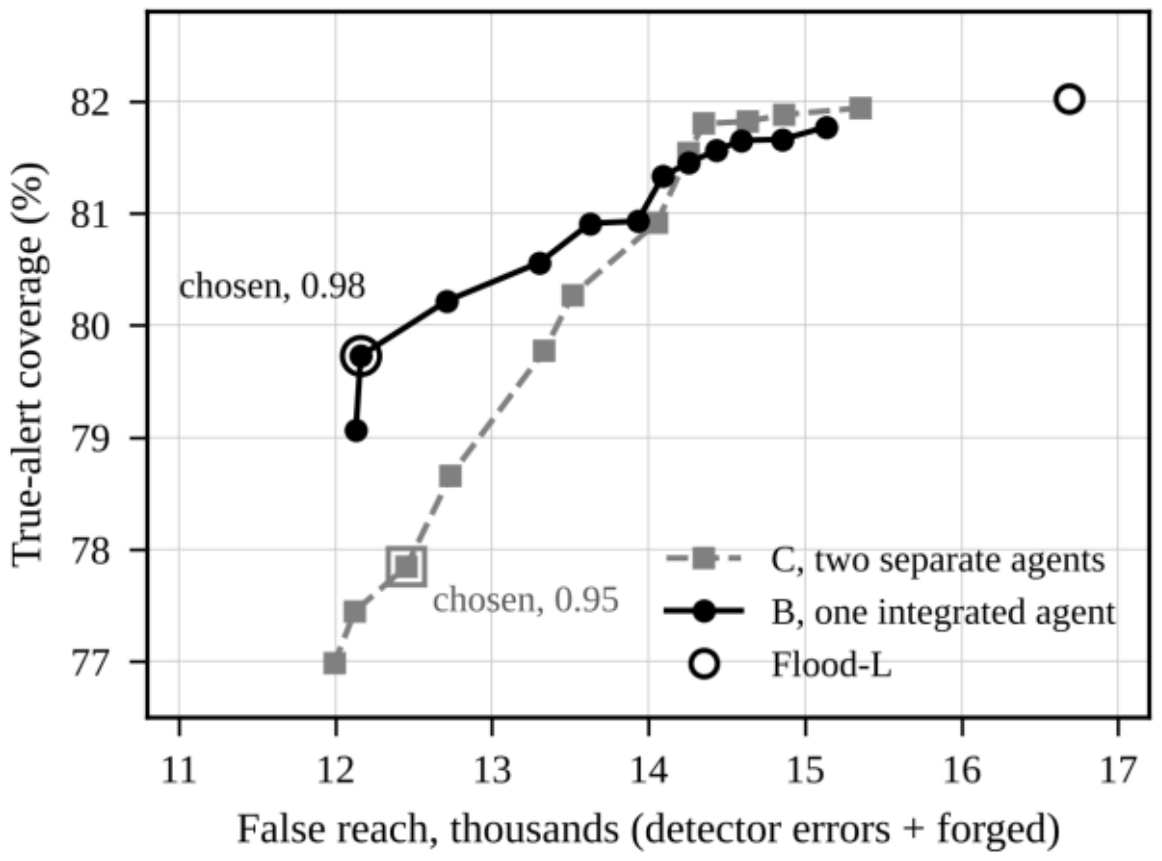

Fig. 2. True-alert coverage against false reach (mistaken plus forged) on Test at each forwarding threshold, 14 attacks and all four attacker behaviors pooled. Larger markers are the thresholds selected on Validation.

The ordering is not the same on Validation, where at equal coverage (83.1%) C has the slightly lower false reach, about 4,400 against 4,538 for B. The AP values are also nearly equal. The evidence for a benefit from raw evidence is therefore limited to the Test split, whereas both models improve clearly on flooding on both splits.

*Omitting the originator.* Without the record of the originating vehicle, forged reach hardly changes (9,383 against 9,312), so the filtering of forged alerts does not depend on the forger having been detected already. Mistaken reach roughly doubles (392 against 183), with 0.8 points more coverage.

### D. *What Forwarding Cannot Remove*

A forger’s own transmission reaches its neighbors under any relay rule. Using ground truth, we compute this minimum forged reach as 9,276, which is 84% of the forged reach under Flood-L (11,046). B reaches 9,312 and C 9,353. They remove 98% and 96% of the part that relaying controls.

TABLE V. DELIVERED ALERTS AGAINST THE RECEIVER'S OWN OBSERVATIONS, FORGING ATTACKERS

| Rule | Forged reach | Corrob. | Contrad. | Unverif. | True alerts: corrob. / contrad. |
| --- | --- | --- | --- | --- | --- |
| A | 10,865 | 1% | 44% | 55% | 29% / 20% |
| Flood-L | 11,046 | <0.5% | 47% | 53% | 34% / 16% |
| C | 9,353 | <0.1% | 48% | 52% | 36% / 16% |
| B | 9,312 | <0.1% | 49% | 51% | 36% / 16% |

The remaining forged alerts have to be handled by the vehicles that receive them. Table V shows how delivered alerts compare with the receiver’s own observations. Fewer than 0.1% of forged alerts are corroborated under B or C, and about half are contradicted. Rejecting contradicted alerts would therefore remove about half of the remaining forged reach, at the price of also rejecting 16% of true alerts, for which the receiver’s detector had missed the attacker. The rest are almost all unverifiable, because at this traffic density a receiver has often heard fewer than three messages from the suspect.

## V. DISCUSSION AND LIMITATIONS

In this setting most of the benefit of a learned forwarding rule is available from detector reports alone. A five-field report is enough to run detection and dissemination as separate agents, which would allow the detection agent to be replaced without exposing its internal features. An integrated agent can expect a modest further gain, and the Validation and Test splits disagree on whether that gain is real.

Several limits apply:

- *Scenario.* All results come from one low-density highway scenario in which most deliveries take one hop. Denser traffic gives relay rules more to decide and may change the comparison.
- *Uncertainty.* The bootstrap intervals reflect variation across attacks. They do not cover variation across scenarios or training seeds.
- *Supervision.* The detector and the forwarding models were trained on the attack types and forging strategy used in testing. The held-out check covers the detector only, and an attacker that adapts to the forwarding rule is not modelled.
- *Channel.* Alerts add no load in the propagation model. Redundancy and broadcast counts indicate the cost, but contention in dense traffic is not captured.
- *Receiver behavior.* We measure which vehicles an alert reaches. How a receiver acts on it was not evaluated.

## VI. CONCLUSION

We studied the relaying of misbehavior alerts between vehicles when no roadside unit is available. With flooding, the detector decides whether true or mistaken accusations spread further. Given the learned detector, a separate dissemination agent that sees only detector reports reaches 67% fewer vehicles with mistaken alerts than flooding and retains 89% of true reach. An integrated agent that also sees the raw evidence improved both figures on Test, but its advantage did not hold on Validation. Separating the two roles behind a narrow interface therefore appears to cost little in this setting.

Either design leaves forged alerts close to the minimum set by the forger’s own broadcast. Future work should evaluate a rule by which receivers reject alerts that contradict their own observations, and repeat the comparison in the denser urban and 7 AM scenarios of the dataset.

## ACKNOWLEDGMENT

Claude (Anthropic) was used to research, help review the experiments, review code and results, cross-checking sources, and review the draft paper. The author is responsible for all of its content.